\documentclass[a4paper,twocolumn,11pt,unpublished]{quantumarticle}
\pdfoutput=1
\usepackage[utf8]{inputenc}
\usepackage[english]{babel}
\usepackage[T1]{fontenc}
\usepackage{amsmath,amssymb,amsthm}
\usepackage{booktabs,microtype,tikz}
\usepackage{needspace}
\usepackage{hyperref}
\definecolor{linkblue}{RGB}{0,60,178}
\hypersetup{colorlinks=true,linkcolor=linkblue,citecolor=linkblue,
  urlcolor=linkblue,pdfdisplaydoctitle=true,bookmarksnumbered=true}
\usepackage[nameinlink,capitalize,noabbrev]{cleveref}
\let\baseeqref\eqref
\renewcommand{\eqref}[1]{\textcolor{linkblue}{\baseeqref{#1}}}
\let\basecite\cite
\renewcommand{\cite}[1]{\textcolor{linkblue}{\basecite{#1}}}
\newtheorem{theorem}{Theorem}[section]
\newtheorem{proposition}[theorem]{Proposition}
\newtheorem{lemma}[theorem]{Lemma}
\newcommand{\lead}[1]{\par\Needspace{5\baselineskip}#1\par\nopagebreak[4]}
\newcommand{\topic}[1]{\par\smallskip\noindent\emph{#1.}\enspace}
\newcommand{\shortcite}[1]{\href{https://arxiv.org/abs/#1}{arXiv:#1}}
\newcommand{\dataseturl}{https://www.scidb.cn/anonymous/71b53b2900e3ba549f44005b12796f85}
\newcommand{\G}{\mathcal G}
\newcommand{\Z}{\mathcal Z_B}
\newcommand{\F}{\mathbb F_2}
\newcommand{\emptyw}{\varnothing}
\newcommand{\word}[1]{\{#1\}}
\numberwithin{equation}{section}
\begin{document}
\normalfont
\hyphenation{Figure Figures Table Tables Section Sections Theorem Lemma Proposition Appendix Appendices}

\title{Optimal Stopping Times for Syndrome Extraction in Two Planar Non-Pauli Codes}
\author{Chunxing Yan}
\email{cxyan@hnnu.edu.cn}
\affiliation{School of Finance and Mathematics, Huainan Normal University, West Dongshan Road, Huainan, Anhui, 232038, China}
\author{Haoqian Pan}
\email[Corresponding author\newline]{52215500040@stu.ecnu.edu.cn}
\affiliation{School of Mathematical Sciences, Key Laboratory of MEA (Ministry of Education) \& Shanghai Key Laboratory of PMMP, and Nantong Institute for Applied Mathematics and Artificial Intelligence, East China Normal University, Shanghai 200241, China}
\affiliation{China Communications Information \& Technology Group Co., Ltd., Beijing 101399, China}
\maketitle
\hypersetup{pdfauthor={Chunxing Yan, Haoqian Pan}}

\begin{abstract}
A quantum memory repeats noisy checks to identify errors, delaying the next operation.
How much of this delay can be avoided if the next device can finish recovery?
We study two planar non-Pauli codes with 300 data qubits each and two measurement orders per round. We allow up to two circuit faults in total or up to two phase errors per region, with a budget $B\ge6$ for the three largest readout error counts in a region with two phase errors. We construct stopping rules and prove matching lower bounds using histories that give identical reports but require incompatible corrections.
If an ideal receiver may finish recovery without the earlier reports, the optimal worst-case release time is $B+8$ rounds. It rises to $2B+7$ if the controller must also restore the state at release whenever the final round is fault-free in the two-fault model.
Saving $B-1$ rounds at release need not shorten the time to full recovery.
\end{abstract}

\section{Introduction}\label{sec:intro}
A quantum memory stores information across many physical qubits. To detect errors without reading the stored information, it measures a set of checks. Their outcomes form the \emph{syndrome}. Repeating the checks helps distinguish data errors from faulty readouts. Each round, however, delays the next operation and can introduce new faults. In one surface-code experiment at distance five, each correction cycle took $1.1\,\mu\mathrm{s}$~\cite{google}.

Adaptive Shor-style and flag-based protocols use past syndromes to decide when to stop \cite{adaptive,tools}. We study this decision for planar codes with non-Pauli checks. One motivation comes from a restriction on logical gates. For two-dimensional topological Pauli stabilizer codes of sufficiently large distance, Bravyi and K\"onig showed that constant-depth circuits of local gates can implement only Clifford logical gates~\cite{bk}. Some planar codes with non-Pauli checks admit non-Clifford logical gates in a single layer of disjoint operations~\cite{codes,warman}. These checks need not commute outside the code space, so their measurement order can affect the outcomes~\cite{jit}.

Suppose a phase error flips two neighboring checks. If it occurs between their measurements, only the second check detects it. A faulty readout on an undamaged block can give the same report. A particular protocol might wait several rounds to distinguish the two cases. How much of this wait is unavoidable, even if the controller can change the measurement order?

Identical reports force the same decision. We therefore ask when one action is safe for every history consistent with the record. Both tasks require the controller to report and correct a fixed, admissible phase error when each check is misread at most twice. This prevents a controller from simply passing every input to the next device. Under \emph{deferred recovery}, a fresh ideal receiver must be able to restore the state without the earlier reports. Under \emph{strict recovery}, the controller must also restore it at release if the last round is fault-free in the two-fault model. The controller is never told which rounds were fault-free.

\Needspace{5\baselineskip}The main contributions of this paper are as follows.
\begin{enumerate}
\setlength{\itemsep}{1pt}
\item We construct two fixed-order rules. One counts disagreements with a candidate syndrome. The other checks for evidence of a recent fault-free round under each possible assignment of faults (\cref{sec:passive,sec:controller}).
\item For each regional budget $B\ge6$ in \cref{sec:model}, we prove optimal worst-case release times of $B+8$ rounds for deferred recovery and $2B+7$ for strict recovery. Indistinguishable histories rule out faster adaptive rules (\cref{th:main}).
\item We give an example at $B=6$ where the deferred rule releases at round 14 and its receiver finishes at round $14+8=22$. The strict rule restores the state at round 19 (\cref{sec:reuse}).
\end{enumerate}

\section{Model and main result}\label{sec:model}
We fix two circuits, carry-free (CF) and Massey cascade (MC), on a square patch of side length $L=5$. Each encodes three logical qubits and uses five physical qubits on each of $2L(L+1)$ edges, for $5\times 2\times 5\times 6=300$ data qubits.

An edge carries a pair of binary strings $(u,c)$ of lengths $(4,1)$ in CF and $(3,2)$ in MC. The product of two edge labels adds the $u$ bits modulo two and adds a bilinear term to the $c$ bits,
\[
 \begin{gathered}
 (u,c)(v,d)=(u+v,c+d+\beta(u,v)),\\
 \beta(u,v)=
 \begin{cases}
 u_1v_2 & \text{in CF},\\
 (u_1v_2,u_2v_3) & \text{in MC}.
 \end{cases}\end{gathered}
\]
Here the coordinates of $u,v$ start at one. A face check equates the products along the two paths around a square. Vertex checks change the local group label, and boundary checks restrict the allowed edge labels. In the Hadamard basis on $c$, the bilinear terms give controlled phases. \Cref{app:cert} describes how we obtain the boundary checks and the gate order.

\subsection{Measurements and admissible orders}\label{sec:orders}
Auxiliary qubits measure the pure $Z$ checks first. Their reports $H$ guide the bit-flip correction $X$. The remaining checks give a word $T$ for phase correction and a set of flag bits. The flags help detect faults that can spread to several data qubits~\cite{flags}. We identify a bit string with its nonzero positions and write $\oplus$ for addition modulo two.

A check in the second group has the form
\begin{equation}\label{eq:check}
 S_j=X^{a_j}Z^{b_j}\prod_{(u,v)\in E_j} CZ_{uv}.
\end{equation}
Here $a_j,b_j$ select wires and $E_j$ lists pairs joined by controlled-$Z$ gates. A nonzero true first syndrome can make the order of these measurements matter. We apply the projections in circuit order. On the $H=0$ subspace the checks commute, so a clean repetition with unchanged $X$ correction gives the same word $T$.

\topic{Two colors}
A phase error $Z$ on wire $q$ flips bit $j$ exactly when $(a_j)_q=1$ in \eqref{eq:check}. Join two checks if one wire flips both. Each wire flips at most two checks. The graph has five connected components, called regions. Give neighboring checks opposite colors. \Cref{tab:regions} gives the sizes. Wires that flip no $T$ bit have trivial phase action on the code and can be omitted from the regional count.

In the adaptive scheme of Berthusen et al.~\cite{selective}, the syndromes of the inner code blocks determine which checks of the outer code to measure. Here every round includes all checks. The controller chooses which color of $T$ comes first, with the order within each color fixed.

\topic{Two properties of the gates}
In a clean round, every flag reads zero for any incoming data state, even when $H\ne0$. Also, a data $Z$ mask passes through a round without feedback unchanged on the data. It may flip auxiliary $X$ readouts. Pauli faults contribute at most an overall sign to this commutation. We prove both facts from the gates in \cref{app:cert}.

\begin{table}[tbp]\centering\small
\setlength{\tabcolsep}{3pt}
\caption{Checks, color classes and connected components at $L=5$.}\label{tab:regions}
\begin{tabular*}{\linewidth}{@{\extracolsep{\fill}}lrrrr@{}}
\toprule
Circuit & \shortstack{$H$\\checks} & \shortstack{$T$\\checks} & \shortstack{Color\\sizes} & Region sizes\\
\midrule
CF & 156 & 141 & 72, 69 & 45, 24, 24, 24, 24\\
MC & 145 & 152 & 78, 74 & 40, 40, 24, 24, 24\\
\bottomrule
\end{tabular*}
\end{table}

\subsection{Fault models}
\topic{Two circuit faults, $\G$}
An encoded input may have undergone passive measurements. At most two faults occur in total, from that earlier history through the last feedback pulse. A fault can flip a preparation or a measurement, apply a nonidentity Pauli after a two- or three-qubit gate, or apply a one-qubit Pauli at a data idle or after a correction pulse. Classical decisions are reliable. No logical gate intervenes.

\topic{Regional faults, $\Z$}
Only data $Z$ errors and flips of reported $T$ bits occur. Feedback is ideal. Each region has $d\le2$ data errors, at entry or during the call. Sort its counts of misreads per check as $e_{(1)}\ge e_{(2)}\ge\cdots$, padding with zeros. In each region require
\begin{equation}\label{eq:budget}
 \begin{aligned}
 d=0&:\quad e_{(1)}\le4,\\
 d=1&:\quad e_{(1)}\le3,\\
 d=2&:\quad e_{(1)}+e_{(2)}+e_{(3)}\le B .
 \end{aligned}
\end{equation}
The controller must work on every history in $\G\cup\Z$. These are alternative bounds on faults. We neither add the two budgets nor assume a probability distribution over fault locations.

\subsection{Release conditions}\label{sec:release}
At the start of each round a deterministic controller chooses one of the two color orders in \cref{sec:orders} using only past reports and its own actions. It must stop at the end of some round on every allowed history and be correct on every branch of positive probability. A \emph{clean} round has no faults, including during feedback. A zero report alone does not certify this.

\topic{Allowed actions}
The controller may apply a data $X$ mask between reading $H$ and measuring $T$. At release it reports a word $v$ and may apply a data $Z$ mask. Either mask may be zero. While all observed $H$ bits and flags are zero, it must leave the data untouched until release. On such a record its final correction must be $Z^{D(v)}$ or an equivalent pure $Z$ on the code, where $D=D_0$ is the decoder in \cref{app:cert}.

\topic{Both tasks}
A \emph{fixed input} is a history in $\Z$ with at most two data $Z$ errors per region, all at entry, and at most two misreads per check. For $d=2$ this costs at most $2+2+2=6\le B$ in \eqref{eq:budget}. On every fixed input the controller must report the true word and correct the input at release. On every allowed history a fresh ideal receiver must be able to restore the original logical state without the earlier reports. Its decoders $A$ and $D_H$ select the wires for bit and phase corrections according to
{\small\setlength{\thickmuskip}{2mu}
\begin{equation}\label{eq:receiver}
 \text{measure }H\to X^{A(H)}\to\text{measure }T\to Z^{D_H(T)} .
\end{equation}}
We ignore global phase. The deadline counts only the rounds up to release.

\topic{Strict task}
On a $\G$ history with a fault-free last round, including feedback, the controller must return the original encoded state at release. If a history fits both models, it must meet both sets of requirements. The deferred task has only the two common requirements.

Let $\tau$ denote the stopping round. A controller's deadline is the largest $\tau$ over all allowed histories and branches of positive probability. We minimize this deadline.

\lead{The main result gives this minimum under each release condition.}
\begin{theorem}\label{th:main}
For either circuit in \cref{tab:regions} and every integer $B\ge6$, the optimal deadlines over causal two-color controllers with the actions in \cref{sec:release} are
\begin{equation}\label{eq:limits}
 \begin{aligned}
 N&=B+8 &&\text{(deferred)},\\
 m&=2B+7 &&\text{(strict)}.
 \end{aligned}
\end{equation}
\end{theorem}

\subsection{Decoder properties used below}\label{sec:properties}
A fault prefix consists of the errors up to a given time. A clean round is aligned when the $X$ correction clears its first syndrome. In $\G$, such a round permits exact recovery by $D_H$ if each cumulative $X$ choice matches a true fault prefix. In $\Z$, $D$ corrects up to two data errors per region. \Cref{app:cert,app:table} give the finite checks for these two properties.

\topic{Residual phase}
Let $E$ be a data $Z$ mask with true word $u$. If the controller reports $v$, its correction changes the syndrome to $u\oplus v$. After \eqref{eq:receiver} the remaining mask is
\begin{equation}\label{eq:residual}
 E\oplus D(v)\oplus D(u\oplus v).
\end{equation}
Its syndrome is $u\oplus v\oplus(u\oplus v)=0$, yet it may change the relative phase of the encoded states. We use this fact in both lower bounds.

\section{Two facts about the observed record}\label{sec:tools}
For an upper bound we need a correction that works for all histories consistent with the record. For a lower bound we need two such histories that require incompatible decisions.

\subsection{Counting disagreements}\label{sec:distance}
Keep the same color order in every round. If a $Z$ error occurs between its two contacts, only the later check sees it that round. Both see it next round.

Two data errors divide a region's history into at most three periods of constant syndrome. To test a candidate word $v$ against $n$ reports, count the disagreements $d_j(v)$ at each check $j$. Write the counts in decreasing order and set
\begin{equation}\label{eq:cost}
 C(v)=d_{(1)}(v)+d_{(2)}(v)+d_{(3)}(v).
\end{equation}

\lead{We first bound how long the reports can imitate a word that never occurred.}
\begin{lemma}\label{lem:dist}
Under $\Z$, if $n\ge C(v)+B+2$, then $v$ is the syndrome of a data-error prefix in that region.
\end{lemma}
\begin{proof}
Suppose no prefix has syndrome $v$. Two errors split time into three periods. In each period choose one check whose true bit differs from $v$. Call the checks $a,b,c$ in time order. For one error use two periods, and for no errors use one. The chosen checks may repeat. Every round without an error disagrees at one of these checks before readout noise.

At most one error round can match all chosen bits. To see this, take two errors in distinct rounds of the window. A match in the first round needs $a$ to see its new value and $b$ its old value. A match in the second needs $b$ to see its new value and $c$ its old value. Thus the contact orders would have to satisfy
\[
 b\text{ before }a\quad\text{and}\quad c\text{ before }b .
\]
If consecutive choices coincide, the chosen bit differs from $v$ both before and after the error. It cannot match in that round. Otherwise the single error in the first of these rounds must flip both $a$ and $b$, so they are neighbors of opposite colors. The same holds for $b$ and $c$. The first order then puts $b$ in the first color and the second puts it in the other color. If the window contains at most one error round, only that round can escape the count.

The chosen checks give at least $n-1$ disagreements. By \eqref{eq:budget}, misreads hide at most $B$ of them for two errors, $2\cdot3=6\le B$ for one, and $4\le B$ for none. Thus \eqref{eq:cost} gives the contradiction
\[
 \begin{aligned}
 C(v)&\ge n-1-B\\
     &\ge (C(v)+B+2)-1-B=C(v)+1.
 \end{aligned}\qedhere
\]
\end{proof}

\subsection{A path with two possible corrections}\label{sec:path}
\begin{figure}[htbp]
\centering
\begin{tikzpicture}[x=.69cm,y=1cm,font=\small]
\draw (0,0)--(8,0);
\foreach \i in {0,...,4}{
 \node[rectangle,draw,fill=white,minimum height=5.6mm,minimum width=6.3mm] at (2*\i,0) {$q_{\i}$};}
\foreach \i in {1,...,4}{
 \node[circle,draw,fill=black!7,inner sep=1.8pt] at (2*\i-1,0) {$c_{\i}$};}
\foreach \i in {0,...,4}{
 \node at (2*\i,-.72) {$\ifnum\i<2 0\else 1\fi$};
 \node at (2*\i,-1.2) {$\ifnum\i<2 1\else 0\fi$};}
\node[anchor=east,font=\small] at (-.39,-.72) {Residual};
\node[anchor=east,font=\small] at (-.39,-1.2) {Correction};
\end{tikzpicture}
\caption{A five-wire path. Squares are data wires and circles are checks. Both patterns give the single defect $c_2$. Adding them fills the path and changes a logical sign.}\label{fig:path}
\end{figure}
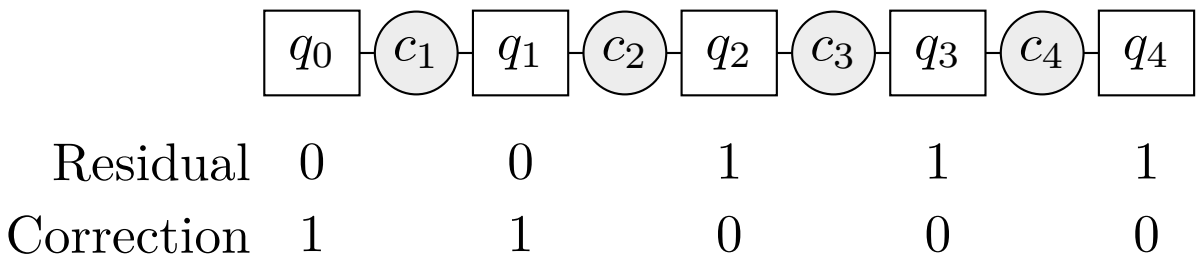

We now give a local test for a wrong logical phase. Along the path in \cref{fig:path}, write $z_i=1$ if wire $q_i$ carries a $Z$ error. The checks read neighboring parities. With all other contributions removed, their bits are
\begin{equation}\label{eq:path}
 \begin{aligned}
 c_i&=z_{i-1}\oplus z_i\\
    &=(1\oplus z_{i-1})\oplus(1\oplus z_i),
 \end{aligned}\quad 1\le i\le4 .
\end{equation}
We use $c_i$ both for a check and for its measured bit. The product of physical $Z$ operators on all five wires changes a logical phase. On one CF path it implements a logical $CZ$ (\cref{app:cert}). The proof only needs a nonconstant sign.

\lead{The next lemma explains why a decoder that corrects two errors must fail on the complementary pattern.}
\begin{lemma}\label{lem:path}
Suppose only this path carries errors in its region. If three or four wires are occupied after the controller acts, fresh recovery completes the full logical string, up to a correction that acts trivially on the code.
\end{lemma}
\begin{proof}
Let $z$ be the residual pattern and let $\bar z=\mathbf1\oplus z$. By \eqref{eq:path} they have the same syndrome. The weight of $\bar z$ is $5-|z|\le5-3=2$. The decoder must therefore correct $\bar z$. Applying that same correction to $z$ leaves $z\oplus\bar z=\mathbf1$ up to equivalence. All masks are pure $Z$, so equivalent corrections have the same logical effect here.
\end{proof}
This is why \cref{sec:release} restricts fixed inputs to two errors per region. The two rows of \cref{fig:path} give identical reports forever, yet no single correction restores both. Errors in other regions can be corrected independently up to equivalence (\cref{app:cert}).

\section{Deferred recovery}\label{sec:deferred}
We prove the first equality in \eqref{eq:limits}. A fixed order suffices to reach the deadline. For the converse, we allow the controller to choose the order after seeing all earlier reports.

\subsection{Upper bound}\label{sec:passive}
Keep the color order fixed and wait passively for $N$ rounds. If any $H$ bit or flag was nonzero, do nothing. Otherwise choose the word with at most two disagreements per bit. Majority makes it unique if it exists. If none exists, report zero and do nothing.

On a fixed input with at most two misreads per check the true word qualifies. For any regional input with a candidate, \eqref{eq:cost} gives $C(v)\le2+2+2=6$, so by \eqref{eq:limits}
\[
 N=B+8=B+2+6\ge B+2+C(v).
\]
By \cref{lem:dist}, the correction removes a prefix in each region. The prefix times may differ. At most two errors remain per region, even if we did nothing.
\topic{Circuit faults}
If we do nothing, the receiver in \eqref{eq:receiver} can correct the passive history. Otherwise at most two faulty rounds split the $N$ rounds into at most three clean runs. By \eqref{eq:limits} the longest has length at least
\[
 \left\lceil (N-2)/3\right\rceil=\left\lceil (B+6)/3\right\rceil\ge \left\lceil 12/3\right\rceil=4 .
\]
Here $H=0$ throughout, so the projected word repeats. A differing bit would give at least four disagreements, above the limit of two. Thus $D(v)$ would restore the state at the end of this run. By \cref{sec:orders}, moving this $Z$ to release only relabels later projections and changes overall Pauli signs. With no intervening feedback, the remaining faults, including any final pulse fault, still number at most two.

\subsection{Lower bound}\label{sec:deferlow}
In \cref{fig:path} take $(1,6,11,16,21)$ in CF or $(0,5,10,15,20)$ in MC. The four checks are $185,187,189,191$ up to reversal.
After two empty reports, orient the path so that $c_2$ precedes $c_3$ in round 3. The fixed input has errors on $q_3,q_4$, hence true word $\word{c_3}$. Flip $c_3$ in rounds 1 and 2, $c_2$ in 4 and 5, and $c_1$ in $N-2,N-1$. The cost in \eqref{eq:budget} is $2+2+2=6\le B$.

On the moving input, insert $Z$ on $q_2$ between its contacts in round 3 and on $q_1$ after its last contact in round 5. Flip $c_1$ in rounds 6 through $B+5$, using $(B+5)-6+1=B$ flips under \eqref{eq:budget}. The two inputs give the same reports through $N-1$, since $N-2=B+6$ by \eqref{eq:limits}.
\begin{center}\small\setlength{\tabcolsep}{2pt}
\begin{tabular*}{\linewidth}{@{\extracolsep{\fill}}lccccc@{}}
\toprule
Round & 1--2 & 3 & 4--5 & $6$ to $B+5$ & $N-2,N-1$\\
\midrule
Report & $\emptyw$ & $\word{c_3}$ & $\word{c_2,c_3}$ & $\word{c_3}$ & $\word{c_1,c_3}$\\
\bottomrule
\end{tabular*}
\end{center}
Before round 3 a clean input with true word $\emptyw$ also fits. It requires a different report from the fixed input. From round 3 the fixed input forces correction of $q_3,q_4$ up to equivalence. On the moving input this leaves three or four wires occupied. By \cref{lem:path} the receiver fills the rest. Thus \eqref{eq:residual} is a logical error at every such stop before $N$. Only the order in round 3 mattered, so the same obstruction applies to any causal order preserving the path contacts.

\section{Strict recovery}\label{sec:timing}
We now prove the second equality in \eqref{eq:limits}. A correction that worked early in the record may leave later errors in place. To meet the strict condition, we look for a recent clean round that supports the proposed correction.

\subsection{A rule based on possible fault times}\label{sec:controller}
Keep the color order fixed. Since the controller cannot see faults, it tracks every possible set $F$ of at most two faulty times. Time 0 covers the history before the call. Times $1,\ldots,n$ are the rounds so far.

\topic{Step 1. Compare reports in the same frame}
Let $a_r$ be the syndrome of the cumulative $X$ correction after the first part of round $r$, with $a_0=0$. Remove the effect of the previous correction from the reported $H_r$ by setting
\begin{equation}\label{eq:frame}
 u_r=H_r\oplus a_{r-1} .
\end{equation}
We call round $r$ aligned in the record if $u_r=a_r$.

\topic{Step 2. Discard impossible sets}
A flag in round $r$ requires $r\in F$. If the first nonzero report occurs at $i$, then $F$ must meet $\{0,\ldots,i\}$. For adjacent rounds we also require
\begin{equation}\label{eq:adj}
 u_{r-1}\ne u_r\quad\Longrightarrow\quad F\cap\{r-1,r\}\ne\emptyset.
\end{equation}
Use the same test for unequal $T$ words when both rounds are aligned and $a_{r-1}=a_r$. Apply each test as its data arrive. Clean rounds have zero flags even before alignment. Two consecutive clean rounds pass the remaining tests by \eqref{eq:frame} and the repetition property in \cref{sec:orders}. Thus the true set survives under $\G$.

\topic{Step 3. Decide whether to change $X$}
After reading $H_n$, change the target to $A(u_n)$ only if every surviving $F$ leaves some occurrence of $u_n$ unmarked. The occurrence may depend on $F$. In symbols, the test is
\begin{equation}\label{eq:x}
 \begin{gathered}
 \text{for every }F\text{ there is an }r\in\{1,\ldots,n\}\setminus F\\
 \text{with }u_r=u_n .
 \end{gathered}
\end{equation}
If it passes, apply the difference from the old target and set $a_n=u_n$. Otherwise keep $a_n=a_{n-1}$. For the true $F$, the unmarked occurrence comes from a clean round. Each new target therefore matches an actual fault prefix.

\topic{Step 4. Decide whether to release}
Require $n\ge3$ and $u_n=a_n$. Let $f$ be the last round in which the target changed, or 1 if it never changed. Require
\begin{equation}\label{eq:stop}
 \begin{gathered}
 \text{for every }F\text{ there is an }r\text{ such that}\\
 r\in\{\max(f,n-2),\ldots,n\}\setminus F\\
 \text{and }(u_r,T_r)=(a_n,T_n).
 \end{gathered}
\end{equation}
If all $H$ bits and flags have been zero, also require an entirely zero record or $R=B+2$ identical final $T$ words. On release apply $Z^{D_{a_n}(T_n)}$.

\topic{If no set survives}
Only $\Z$ remains possible, so no $X$ change has occurred. If the last set disappears at $n$, run the deferred test of \cref{sec:passive} on the whole record at $\max(n,N)$. Its proof works for every length at least $N$.

\subsection{Upper bound}\label{sec:deadline}
\lead{We check that the rule returns the right state and stops by the claimed round.}
\begin{proposition}\label{prop:upper}
The rule in \cref{sec:controller} meets the strict deadline $m=2B+7$.
\end{proposition}
\begin{proof}
Under $\G$, apply \eqref{eq:stop} to the true $F$. It gives a clean aligned round $r$ with $T_r=T_n$. By \eqref{eq:x} each target came from a true prefix. The final $Z$ correction would restore the state at $r$. There is no later $X$ change by the choice of $f$ in \eqref{eq:stop}. On this fixed branch the suffix is passive. By \cref{sec:orders,sec:passive}, moving $Z$ to release leaves a recoverable state. If round $n$ is clean, take $r=n$ for immediate recovery.

Under $\Z$ an all-zero record permits zero correction. Three zero reports rule out a different fixed truth with at most two misreads per bit. For $R$ identical words $v$, \eqref{eq:cost} gives $C(v)=0$. Hence $R=B+2=C(v)+B+2$ and \cref{lem:dist} applies. Any fixed truth must equal $v$.

Three initial zero rounds suffice. Otherwise let $i\le3$ be the first nonzero round. Every surviving $F$ uses at least one mark by $i$. Look at rounds $i+1$ through $i+R$.

\topic{A flag or an internal conflict occurs}
A flag or a difference detected by an adjacent test forces the other mark into this interval. After that event every later round is unmarked in every surviving set. The next round aligns by \eqref{eq:x}. At most $R$ further rounds give the required constant word if the regional test still applies.

\topic{Neither occurs}
By \eqref{eq:adj} all $u$ values in the interval agree. At least one of the first two occurrences is unmarked for each $F$. By \eqref{eq:x}, the controller aligns by the second round. The aligned $T$ words then agree. If the regional test applies, alignment held from the start. Thus \eqref{eq:stop} and the extra test hold by $i+R$.

If all sets disappear, the fallback waits at most until the later of that time and $N$. Since $N=B+8\le 2B+4=2R$ for $B\ge6$, the deadline satisfies
\begin{equation}\label{eq:deadline}
 \begin{aligned}
 \tau&\le\max(N,i+2R)\le3+2R\\
     &=3+2(B+2)=2B+7=m .
 \end{aligned}\qedhere
\end{equation}
\end{proof}
With only $\G$, the interval in \eqref{eq:deadline} can be shortened to three rounds. Two aligned reports after the first round leave one unmarked. A forced conflict requires only one more round. The resulting upper bound is $3+3+1=7$, with no optimality claim.

\subsection{A record that rules out early release}\label{sec:forced}
\begin{table*}[t]\centering\small
\caption{Gate faults producing \eqref{eq:record}. The signs $+$ and $-$ denote the original and exchanged orders. Pauli labels follow the listed wire order. A pair of ticks is given in $+,-$ order. Wires, checks and ticks start at zero.}\label{tab:gates}
\begin{tabular*}{\linewidth}{@{\extracolsep{\fill}}llrlll@{}}
\toprule
Round & Circuit & Check & Tick & Gate and wires & Fault\\
\midrule
3 & CF $+$ & 186 & 3 & $CZ(552,4)$ & $IY$\\
3 & CF $-$ & 192 & 1 & $CZ(558,24)$ & $IY$\\
3 & MC $\pm$ & 143 & 22 / 11 & $CCZ(499,20,176)$ & $ZZI$\\
$s$ & CF $\pm$ & 282 & 16 / 6 & $CCZ(701,121,124)$ & $ZZI$\\
$s$ & MC $\pm$ & 282 & 19 / 6 & $CCZ(866,122,124)$ & $ZZI$\\
\bottomrule
\end{tabular*}
\end{table*}
We first give a $\G$ history that forces the controller to act on the most recent word. We then construct a regional history on which that action fails. The two histories have the same $H$, flags and $T$ reports up to the proposed stop. A deterministic controller therefore chooses the same orders on both histories, round by round.

\begin{figure}[htbp]\centering
\begin{tikzpicture}[x=.428cm,y=1cm,font=\small]
\foreach \x/\w/\v/\g in {0/2/0/5,2/1/P/19,3/7/V/7,10/1/W/19,11/8/U/7}{
\fill[black!\g] (\x,.02) rectangle (\x+\w-.04,.53);
\node at (\x+.5*\w,.27) {$\v$};}
\foreach \x in {1,...,19} \node[font=\scriptsize,inner sep=0pt] at (\x-.5,.73) {\x};
\foreach \x in {2.5,10.5} {\draw (\x,.02)--(\x,-.16);\fill (\x,-.16) circle (1.6pt);}
\draw (13.5,.02)--(13.5,-.43)--(12.9,-.43) node[left,font=\footnotesize] {deferred release at 14};
\draw (17.5,.02)--(17.5,-.90)--(16.9,-.90) node[left,font=\footnotesize] {conflict at 18};
\draw (18.5,.02)--(18.5,-1.37)--(17.9,-1.37) node[left,font=\footnotesize] {strict recovery at 19};
\end{tikzpicture}
\caption{The reports in \eqref{eq:record} for $B=6$. Dots mark faults in rounds 3 and 11. The last eight reports agree. The first seven of them still allow a conflicting history.}\label{fig:time}
\end{figure}
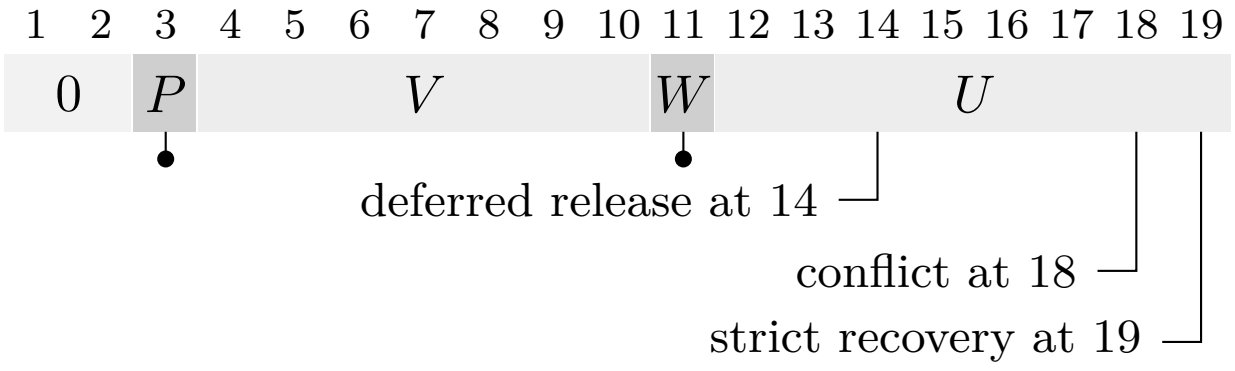

Set $s=B+5$. The first fault occurs in round 3 and the second in round $s$. Both are specified in \cref{tab:gates}. All $H$ bits and flags remain zero. The second fault adds bit 282 for one round, then bit 283 replaces it. Thus
\begin{equation}\label{eq:record}
 \begin{aligned}
 &(T_1,\ldots,T_m)=\\
 &\quad\bigl(\emptyw,\emptyw,P,\underbrace{V,\ldots,V}_{4\text{ to }s-1},W,
 \underbrace{U,\ldots,U}_{s+1\text{ to }m}\bigr),
 \end{aligned}
\end{equation}
where $W=V\oplus\word{282}$ and $U=V\oplus\word{283}$. The first fault fixes the pair $(P,V)$, as follows.
\begin{center}\small
\begin{tabular*}{\linewidth}{@{\extracolsep{\fill}}llll@{}}
\toprule
Circuit & Order in round 3 & $P$ & $V$\\
\midrule
CF & Original & $\word{2,160}$ & $P\cup\word{186}$\\
CF & Exchanged & $\word{14,164}$ & $P\cup\word{192}$\\
MC & Either & $\word{143}$ & $\word{191}$\\
\bottomrule
\end{tabular*}
\end{center}
For example, in CF the $X$ part of $Y_4$ has zero $H$ syndrome and changes bit 186. That check has already touched wire 4. Checks 2 and 160 see the $Z$ part later in the round, so bit 186 first appears in round 4. In both circuits check 283 touches the affected wire one tick before the fault at check 282. \Cref{fig:time} shows the last possible stopping points when $B=6$.

Fix the first round $n<m$ at which the controller proposes to stop on \eqref{eq:record}. We may use a different alternative history for each $n$. All its physical events can be fixed before replay because the common reports determine the orders.

\topic{Rounds 1 and 2}
An empty input and a fixed input of true word $\word{283}$ can both give empty reports. The latter hides bit 283 at most twice. The fixed-input requirement forces different reports, so neither round permits release.

\topic{Round 3}
A late $Z$ means one inserted after its last relevant contact in a round. Place a late $Z$ in round 2 on wire 4 or 24 in CF, according to the order in round 3, or on wire 178 in MC. Round 3 is clean and requires correction of $P$. A fixed empty input can instead misreport just the bits in $P$ that round. It requires the empty report.

\topic{Rounds 4 through $m-1$}
Except at $s$, the last round in \eqref{eq:record} up to $n$ is clean. At $n=s$, keep the first fault and replace the second by a late $Z$ in round $s-1$ on wire 290 in CF or 291 in MC. This gives $W$ at a clean round $s$. In each case strict recovery forces the correction of $T_n$ up to equivalence. Two pure $Z$ corrections that restore the same state for all encoded inputs differ by a scalar on the code. Their ratio commutes with the regional errors below, so changing representatives cannot resolve the conflict.

\subsection{Regional histories with the same reports}\label{sec:alt}
Each row of \cref{tab:chains} gives a path with the incidence pattern of \cref{fig:path}. The component carrying $P$ and the three path components are distinct. The first check $c_1$ of the relevant path accounts for the bit that the strict correction must remove. On this path the correction therefore adds $q_0$, up to equivalence.

\begin{table*}[t]\centering\small
\caption{Paths for the strict lower bound. In the exchanged order in round 3, reverse both lists in the first CF row. The last column gives the phase mask of the full path (\cref{app:cert}).}\label{tab:chains}
\begin{tabular*}{\linewidth}{@{\extracolsep{\fill}}llllr@{}}
\toprule
Use & Circuit & Wires $q_0,\ldots,q_4$ & Checks $c_1,\ldots,c_4$ & Mask\\
\midrule
First run & CF & $2,7,12,17,22$ & $186,188,190,192$ & 136\\
          & MC & $20,15,10,5,0$ & $191,189,187,185$ & 170\\
Round $s$ & CF & $290,260,230,200,170$ & $282,258,234,210$ & 170\\
          & MC & $291,261,231,201,171$ & $282,258,234,210$ & 204\\
Last run & CF & $121,116,111,106,101$ & $283,278,273,268$ & 204\\
         & MC & $122,117,112,107,102$ & $283,278,273,268$ & 240\\
\bottomrule
\end{tabular*}
\end{table*}

\topic{The common part}
In CF place a late $Z$ in round 2 on wire 4 or 24 as above. In MC flip report 143 in round 3. For $n\ge s$, also put a late $Z$ in round 3 on the first path's $q_0$ to produce $V$ and flip report 282 in round $s$.

\topic{Stopping at $s$}
Add two late errors on $q_1,q_2$ of the middle path in round $s$. Neither is reported that round. The forced correction adds $q_0$. The three occupied wires then give the conflict in \cref{lem:path}. The middle path used only one misread.

\topic{Stopping in either constant run}
Take $t=4$ on the first path if $4\le n<s$. Take $t=s+1$ on the last path if $s<n<m$. We need only $c_1$ to be reported from $t$ through $n$ on the selected path. The maximum number of flips we will use is $n-t$. In the two runs, respectively, \eqref{eq:limits} gives
\begin{equation}\label{eq:flips}
 \begin{aligned}
 n-t&\le (s-1)-4=B,\\
 n-t&\le(m-1)-(s+1)\\
    &=(2B+6)-(B+6)=B.
 \end{aligned}
\end{equation}

If $c_2$ comes before $c_1$ in round $n$, flip $c_1$ from $t$ to $n-1$. In round $n$ insert $Z$ on $q_1$ between the two contacts. Only $c_1$ sees it. Add a late error on $q_4$. The occupied wires after correction are $q_0,q_1,q_4$.

If $c_1$ comes before $c_2$, then $c_3$ also comes before $c_2$ because $c_1,c_3$ have the same color. Put a late $Z$ on $q_1$ at $t-1$ and hide $c_2$ from $t$ to $n-1$. At $n$ insert $Z$ on $q_2$ between $c_3$ and $c_2$. It cancels the bit at $c_2$ and leaves $c_1$ visible. The occupied wires after correction are $q_0,q_1,q_2$.

Both orders meet \eqref{eq:budget} by \eqref{eq:flips}. Both leave three occupied wires, so \cref{lem:path} gives a logical error. The phase masks for the three paths in \cref{tab:chains} are $(136,170,204)$ in CF and $(170,204,240)$ in MC. This last argument uses the two colors. It does not cover arbitrary orders.

\begin{proof}[Proof of \cref{th:main}]\leavevmode\newline
The controller in \cref{sec:passive} achieves $N$, and \cref{sec:deferlow} excludes any smaller deferred deadline. For the strict task, \cref{prop:upper} gives $\tau\le m$ by \eqref{eq:deadline}. For every $n<m$, \cref{sec:forced,sec:alt} give incompatible corrections on identical records. Thus no strict controller has a deadline below $m$. This proves both equalities in \eqref{eq:limits}.
\end{proof}

\section{Consecutive correction cycles}\label{sec:reuse}
The deadlines in \cref{th:main} end at release. If the next cycle starts before ideal recovery, it inherits any residual error. In single-shot error correction, Bomb\'in bounds the residual noise so that the code can tolerate further errors~\cite{single}. We ask how many new faults the next cycle can tolerate under our deterministic budgets.

\subsection{A failure after deferred recovery}
\begin{table}[!tbp]\centering\small\setlength{\tabcolsep}{2pt}
\caption{Two fresh data errors after release. A nonzero mask means that at least one logical basis label changes sign relative to label 0.}\label{tab:reuse}
\begin{tabular*}{\linewidth}{@{\extracolsep{\fill}}llrrcc@{}}
\toprule
Circuit & \shortstack{First\\policy} & \shortstack{First\\rounds} & \shortstack{Next\\rounds} & \shortstack{Final\\$T$} & \shortstack{Phase\\mask}\\
\midrule
CF & Deferred &14&8&$\emptyw$&204\\
CF & Strict &19&8&$\emptyw$&0\\
MC & Deferred &14&8&$\emptyw$&240\\
MC & Strict &19&8&$\emptyw$&0\\
\bottomrule
\end{tabular*}
\end{table}
Use \eqref{eq:record} with fixed order and $B=6$. At $N=14$ no fixed word has at most two disagreements per bit. Bit 283 is absent for eleven rounds and present for three. The deferred rule applies no correction. Its last three rounds are clean. For this comparison the receiver starts with an empty record and uses the strict rule of \cref{sec:controller} on the noiseless continuation. It sees the same nonzero $T$ word in every round, with $H=0$ and no flags. The all-zero exception never applies. The first constant suffix of length $R=B+2=8$ passes \eqref{eq:stop}. On this history the completion times are therefore $14+8=22$ and $19$, respectively. This comparison concerns one implementation. Neither deadline includes the ideal test in \eqref{eq:receiver}.

Now insert two fresh data errors before the next measurement. Use wires $(111,116)$ in CF and $(112,117)$ in MC. No logical gate intervenes. Apply the same iterative receiver to both states. \Cref{tab:reuse} shows that the final syndrome alone misses the difference.

In CF the first call leaves the slice of wire 121. The two new errors occupy slices 111 and 116. The receiver adds 101 and 106. These are the five wires of the last CF path in \cref{tab:chains}. By \eqref{eq:path}, their syndrome vanishes. Their logical phase survives a third clean call. This example concerns the stated deferred controller. A different interface could pass extra information to the receiver.

\subsection{A sufficient condition for repeated strict recovery}
For each call, let $b$ count faults in the final uninterrupted run of faulty rounds, including pulses. Set $b=0$ if the last round is clean. Let $e$ count new faults through the next release.

\lead{The next result specifies how many faults can safely cross a call boundary.}
\begin{proposition}\label{prop:repeat}
Suppose the first storage call satisfies $\G$ and every boundary satisfies $b+e\le2$. The strict rule preserves recoverability through any finite sequence of these calls.
\end{proposition}
\begin{proof}
Take the clean witness from \eqref{eq:stop} for the true fault set. If the last round is clean, use that round. Otherwise the witness is among the previous two rounds. If a later clean round exists, it immediately follows the witness. The frame has not changed, so the two clean rounds give the same word.

There is no later change of the $X$ target. By \cref{sec:orders}, we can move the final correction to the last clean round. The remaining $b$ faults form the passive entry of the next call. That call sees at most $b+e\le2$ faults in total, so \cref{prop:upper} applies again. Induction proves the claim.
\end{proof}
The controller cannot observe $b$ or $e$. Thus \cref{prop:repeat} gives a condition on physical histories, not an additional stopping test.

\section{Numerical verification and scope}\label{sec:checks}
The proof for arbitrary $B$ uses counting and the finite circuit properties in \cref{app:cert,app:table}. Here we check three parts of the argument separately. Each syndrome term retains eight signed amplitudes. On deterministic prefixes the reported branch has probability one for every logical label. For the other trials we sample branches by their integer Born weights.

\subsection{Identical records under changing orders}
We replayed the histories in \cref{sec:forced,sec:alt} at each $B=6,\ldots,24$. For each candidate stop $n$ we split the cases by the third and final order choices when present. We propagated both choices at every other round. We merged two paths only when their data translation, signed amplitudes and denominator agreed exactly.

Counting multiplicities gives $2^n$ order strings at length $n$. At $B=6$, \eqref{eq:limits} gives $m=19$, so each circuit contributes
\[
 \sum_{n=1}^{m-1}2^n=2^{19}-2=524{,}286
\]
early prefixes of the constructed record. This count concerns order strings on that record. It counts neither independent trials nor all possible controllers. Separately, we replayed 480 unmerged strings per circuit at $B=6,7,12,24$ using the physical gate times.

\subsection{Controller implementations}
The timing rules in \cref{sec:passive,sec:controller} reach both deadlines on the fixed-order history \eqref{eq:record} in each circuit at all $24-6+1=19$ budgets. In another 256 two-fault trials per circuit, with both faults in the first three rounds, each controller passed the fresh recovery test \eqref{eq:receiver}. The strict controller also restored the state on every trial with a clean last round. These samples test the implementation. The proof of \cref{th:main} does not rely on their frequency.

\subsection{State-vector checks}
A separate double-precision gate implementation used PennyLane Lightning GPU and cuStateVec on four RTX 5090 GPUs. We checked 19 noiseless templates, 2,420 representative single faults and 1,084 sampled two-fault cases on 2 to 18 wires. Over 72,394 raw outcomes, the maximum discrepancy of the unnormalized conditional vectors after removal of one global phase per outcome was below $3.90\times10^{-16}$. Both implementations share the compiled circuit definitions.

In a separate nine-qubit test, four ancillas measured adjacent $X$ parities on five data qubits in $(|+\rangle^{\otimes5}+i|-\rangle^{\otimes5})/\sqrt2$. All 112 fixed controls returned to the input. All 232 deliberately conflicting examples reached an orthogonal state with zero syndrome. Of these, 120 represented the strict lower bound and 112 tested earlier order changes. This checks the mechanism in \cref{lem:path} on nine qubits. It gives no estimate of a physical error rate.

\subsection{Scope}
The ambiguity in the opening example persists even when the controller can reverse the order of the checks. For deferred recovery, it suffices to identify a correctable prefix in each region or leave recovery to the receiver. Strict recovery also requires evidence for the correction near release. Under the assumptions of \cref{th:main}, that requirement costs $B-1$ rounds.

The model counts full rounds. It fixes terminal corrections and omits variations in gate and feedback times. A larger set of orders might avoid the local construction. The deterministic budgets do not imply a circuit-level threshold, a bound for increasing $L$, or a resource advantage over another architecture.

\onecolumn
\appendix
\crefalias{section}{appendix}
\crefname{appendix}{Appendix}{Appendices}
\Crefname{appendix}{Appendix}{Appendices}
\section{Finite recovery certificate}\label{app:cert}
For $k=3$ and $L=5$, the supplement~\cite{replication} gives the boundary subgroups of the edge groups in \cref{sec:model}. Each basis vector of a subgroup's orthogonal complement in $\F^5$ gives a check with $Z$ on the selected $u$ bits and $X$ on the selected $c$ bits.

We number rounds from 1 and wires, checks and ticks from 0. In check order, we place each gate at the first tick after its predecessor and all prior uses of its wires. This reproduces both schedules in the supplement. For the other order we exchange the color blocks.

\topic{Flags and phase corrections}
A flag is an auxiliary qubit prepared in $|0\rangle$ and measured in the $Z$ basis. To follow its value on a computational basis branch, assign a distinct bit to each data input and each $|+\rangle$ preparation. A zero preparation gives the zero form. A controlled-$X$ gate adds its control bit to its target modulo two. Diagonal gates preserve the bits. In both orders, the linear form at each flag readout is identically zero, for all 65 flags in CF and all 162 in MC. Thus every branch has zero flags in a clean round, including superpositions with nonzero $H$.

For a data $Z$ mask, the diagonal gates commute with it. Every controlled-$X$ has an auxiliary control $a$. For target $q$,
\[
 \mathrm{CX}_{a,q}\,Z_q\,\mathrm{CX}_{a,q}=Z_a Z_q,\qquad
 \mathrm{CX}_{a,q}\,Z_a\,\mathrm{CX}_{a,q}=Z_a .
\]
Hence the data mask is unchanged. A propagated auxiliary $Z$ changes only an $X$ readout. At a Pauli fault it commutes up to sign. The parity flips agree with \eqref{eq:check} for all 300 single-wire masks and hence, by linearity, for every mask. We keep the branch and gate order fixed, so relabeling a report does not trigger new feedback.

\subsection{From a syndrome to a correction}
Let $H(x)$ be the first syndrome of an $X$ mask $x$. Write $Mz$ for the change in $T$ caused by $Z^z$. For each logical direction let $Wz$ record the parities of its five transverse slices. In edge coordinates the direction lists are VHHV for CF and HVH for MC. Column reduction over $\F$ gives a basis for $\ker M$. For each basis element, every five-bit section of $Wz$ is either all zeros or all ones. Thus, in any one direction,
\begin{equation}\label{eq:slice}
 Mz=Mz'\quad\Longrightarrow\quad W(z\oplus z')\in\{00000,11111\}.
\end{equation}
The all-one sections have phase masks $(170,204,136,240)$ in CF and $(170,204,240)$ in MC, obtained from the eight dressed logical translations. Bit $i$ compares logical label $i$ with label 0. Masks $170,204,240$ are the three single-bit signs. Mask $136=2^3+2^7$ changes only labels 3 and 7, where both low bits are one. It represents a logical $CZ$ on those bits. Thus CF has four phase directions on three logical qubits.

The decoder solves $Mz=t$. For $H=0$ it selects the orientation of each section of weight at most two, then solves jointly for the syndrome and the resulting logical label. By \eqref{eq:slice} the other orientation has weight at least $5-2=3$. Each data wire touches at most one slice in a given direction. Each direction lies in a single region. Two errors per region are therefore correctable. This also permits a different prefix time in each region in \cref{sec:passive}.

\subsection{Circuit faults}
Write a propagated fault as an $X$ translation, a linear phase, a product of quadratic $CZ$ factors and classical flips. Expand each factor of \eqref{eq:check} using
\begin{equation}\label{eq:cz}
 CZ_{uv}=(I+Z_u+Z_v-Z_uZ_v)/2 .
\end{equation}
The check includes both ancilla branches and keeps products in physical order. Moving $X^x$ through a quadratic phase $f$ adds $f(y+x)+f(y)$, which is linear up to a constant. Let $K(x)$ collect its slice supports over all checks.

For each syndrome $h$, choose $A(h)$ with minimum weight among sums of two allowed translations with syndrome $h$. Break ties by integer mask. Pad shorter histories by the identity. For each pair $x,y$ with $H(x\oplus y)=h$, we reduce
\begin{equation}\label{eq:rem}
 r=x\oplus y\oplus A(h)
\end{equation}
to a sum of check translations. For each product, take the union of the slice supports of its checks. If two products are possible, choose the smaller support by cardinality, then by integer mask. Call it $J$. The allowed translations include data Paulis at idles and after feedback.

\section{Verification of the correction tables}\label{app:table}
For each fault with translation $x$, let $U_x$ be its phase support enlarged by $K(x)$. Keep distinct supports for the same $x$, and likewise for $y$. A confirmed frame corresponds to a prefix containing zero, one or both faults. For this order the phase support lies in
\begin{equation}\label{eq:union}
 J\cup U_x\cup U_y\cup K(A(H(x))).
\end{equation}
To check the full prefix, solve \eqref{eq:rem} for $A(h)=x\oplus y\oplus r$. Derivatives add up to constants over $\F$. Each generating translation in $r$ contributes only within the phase support of its check. Hence
\[
 K(A(h))\subseteq K(x)\cup K(y)\cup J\subseteq U_x\cup U_y\cup J .
\]
Thus only the first fault needs the extra term in \eqref{eq:union}. We check both orders. Products and repeated projections preserve the bound. Commuting Paulis changes only global signs.

The bound in \eqref{eq:union} also covers two faults in one check circuit. The gate sequences in both circuits confirm that no check acts twice on the same data wire. An error left on that wire therefore cannot spread within the check. Auxiliary bit flips add modulo two. At a data gate, a flipped control toggles an $X$, $Z$ or $CZ$ factor. Thus the translation is $x\oplus y$, and repeated phase factors cancel, leaving phase support in $U_x\cup U_y$.

Group translation pairs by $h$. When each section in a group has support of size at most two, majority fixes its orientation. Otherwise form the set $\mathcal P$ of all subsets of the allowed supports in each direction. For each such group, we verified by exhaustive computer enumeration that
\begin{equation}\label{eq:complement}
 p\in\mathcal P\quad\Longrightarrow\quad \mathbf1\oplus p\notin\mathcal P .
\end{equation}
By \eqref{eq:slice} and \eqref{eq:complement}, each allowed syndrome fixes a unique orientation for $D_h$. All terms in \eqref{eq:cz} reaching that syndrome give the same corrected logical action. Their sum is a scalar multiple of the identity, possibly zero, as required for exact recovery \cite{kl}.

\begin{center}\begin{minipage}{\linewidth}\centering\small
\captionsetup{type=table}\caption{Fault enumeration. Exceptional groups require the test \eqref{eq:complement}.}\label{tab:cert}
\begin{tabular*}{\linewidth}{@{\extracolsep{\fill}}lrrrr@{}}
\toprule
Circuit & Gate labels & Translation pairs & $H$ groups & Exceptional\\
\midrule
CF & 27,368 & 721,801 & 311,380 & 5,973\\
MC & 40,152 & 1,457,778 & 786,813 & 8,774\\
\bottomrule
\end{tabular*}
\end{minipage}\end{center}
The gate labels in \cref{tab:cert} include all $3\times300=900$ single-data-qubit Paulis per circuit. At $L=5$, a second enumeration with the same gates and the pivot order reversed reproduced the counts in the table and verified \eqref{eq:complement} for every exceptional group.

\Needspace{5\baselineskip}
\section*{Data and code availability}
The \href{\dataseturl}{Science Data Bank record}~\cite{replication} provides access to the circuit data, numerical results and verification code.

\Needspace{6\baselineskip}
\section*{Author contributions}
Both authors checked the results and take full responsibility for the work.

\noindent\textit{Declaration on the use of AI.}\enspace
The authors used ChatGPT (6.3 Astra) and Gemini (Carbon) to discuss the proofs,
identify possible gaps in the arguments, and polish the language throughout the manuscript.
\end{document}